# Systematic Evaluation of Metal-Seeded $Al_2O_3$ Encapsulation Strategies for Scalable Graphene Field-Effect Transistor Fabrication

*Anni Virta[1*], Miika Soikkeli[1], Anton Murros[1], Leire Morillo[2], Alba Centeno[2], Amaia Rebollo[2], Amaia Zurutuza[2], Olli-Pekka Kilpi[1].*

[1]VTT Technical Research Centre of Finland Ltd, P.O. Box 1000, FI-02044 VTT, Espoo, Finland

[2]Graphenea S.A., Paseo Mikeletegi 83, 20009-San Sebastian, Spain

Graphene field-effect transistors (GFETs) are highly sensitive to surface adsorbates, making device performance susceptible to extrinsic doping, hysteresis, and carrier mobility degradation. While encapsulation can mitigate the influence of these adsorbates, the chemically inert surface of graphene limits dielectric nucleation, complicating the deposition and often requiring surface modification. Here, we present a systematic comparison of atomic layer deposited (ALD) $Al_2O_3$ encapsulation strategies, investigating the impact of metal seeding and pre-deposition annealing on the electrical performance of GFETs. Three distinct encapsulation approaches are applied on an identical device platform, allowing for a statistical analysis of Dirac voltage, hysteresis, and carrier mobility. Metal-seeded encapsulation yields near-zero Dirac voltages (~0.2 V) with reduced device-to-device variability and significantly decreased hysteresis compared to direct ALD. The improved electrical performance, however, is accompanied by reduced carrier mobility likely due to increased graphene-dielectric interface scattering. An additional annealing step restores the carrier mobility while preserving the improved charge-neutrality-point stability offered by metal seeding. Mobilities exceeding 2000 $cm^2$ $V^{-1}$ $s^{-1}$ are maintained across all encapsulation strategies. These findings provide quantitative insight into scalable GFET encapsulation strategies.

# 1. Introduction

Since its isolation in 2004[1], graphene has emerged as a promising two-dimensional material with exceptionally high carrier mobility[2,3], electrical tunability and sensitivity[4] to its environmental and interfacial charges. Among graphene-based electronic devices, the graphene field-effect transistor (GFET) is one of the most widely investigated device architectures. In GFETs, performance is governed by intrinsic carrier transport and parasitic components such as interactions at the graphene-dielectric interface. Owing to graphene’s unique properties, GFETs have attracted interest for applications in integrated photonics and optoelectronics[4,5], gas sensing[6], and biosensing[7,8]. The absence of a native oxide, however, leaves graphene highly susceptible to surface contamination and charge-induced scattering, resulting in reduced carrier mobility[9,10], increased hysteresis[11], and unintentional doping, often observed as shifts in the graphene charge neutrality point during device operation[12].

Device encapsulation is widely adopted as an effective solution to mitigate the performance degradation caused by ambient air, humidity, and process-induced contaminants. The isolation of the graphene channel with an additional encapsulation layer can suppress the extrinsic channel doping[13,14], reduce the device-to-device variation and reduce hysteresis[15,16]. Beyond these immediate electrical improvements, encapsulation has also been shown to improve long-term stability and operational robustness in GFETs.[16] GFETs with the highest carrier mobility have been realized using passivation by van der Waals heterostructures in which graphene is encapsulated between hexagonal boron nitride (hBN) layers, enabling good passivation and preserving the intrinsic transport properties of graphene.[17–19] However, such approaches typically rely on the exfoliation and transfer of individual flakes, complicating manufacturing and limiting the compatibility with large-scale fabrication. Among scalable wafer-scale encapsulation approaches, atomic layer deposited (ALD) dielectrics, such as $Al_2O_3$, are particularly attractive due to their conformal surface coverage, precise thickness control, and compatibility with established semiconductor fabrication processes.[17,18] The chemically inert surface of pristine graphene, however, poses a fundamental challenge for ALD nucleation, as direct deposition typically initiates only from defects and step edges.[19,20] To overcome this limitation, surface treatments and/or metal seeding layers are commonly employed to enable continuous encapsulation and a controlled graphene-dielectric interface.[21]

While surface treatments and seeding layers have been widely demonstrated to promote ALD nucleation on graphene[21–24], their impact on the electrical performance of GFETs remains insufficiently explored through systematic comparative studies. Although metal seeding layers enable improved dielectric uniformity, they may introduce charged impurities and charge traps at or near the graphene-dielectric interface, thereby increasing hysteresis and degrading carrier mobility due to increased scattering[21]. Quantifying the extent to which these factors limit GFET performance requires direct statistical comparisons across multiple devices and encapsulation strategies.

In this work, we focus on encapsulation strategies based on standard ALD processes, providing a fabrication route that is more readily scalable than hBN-based heterostructures. We systematically compare the effect of a metal seeding layer and an additional surface annealing step prior to the dielectric deposition on the electrical performance of GFETs. By implementing multiple encapsulation strategies on an identical device platform, we enable a systematic, quantitative comparison of their impact on Dirac point stability, carrier mobility, and hysteresis across a statistically representative set of devices. We demonstrate a high-mobility $Al_2O_3$-encapsulated GFET architecture that combines robust electrical performance with compatibility for large-scale fabrication flows.

# 2. Materials and methods

A cross-sectional schematic illustration of bottom-gated GFETs is shown in Figure 1a. The devices were fabricated on 200 mm p-type Si wafers coated with a 300 nm thick LPCVD-deposited $Si_3N_4$ layer. A local back-gate stack consisting of Ti (3 nm) and Au (30 nm) was deposited by electron-beam evaporation and patterned using a lift-off process. The same fabrication process was applied to define the source and drain electrodes. A bilayer gate dielectric stack of $Al_2O_3$ (7 nm) and $HfO_2$ (3 nm), deposited by ALD at 200 °C, was employed to support a biosensing-compatible device architecture, in which the graphene channel can be exposed in a controlled and selective manner. CVD-grown monolayer graphene was transferred at wafer-scale by Graphenea and patterned using $O_2$ plasma etching with a polydimethylglutarimide (PMGI)/AZ5214 bilayer resist photolithography process to achieve low-residue channel patterning. The fabrication flow, including the gate stack, dielectric integration, and graphene patterning, was developed and demonstrated in our previous work.[25]

Following graphene patterning, three encapsulation strategies ($E_1$–$E_3$) were implemented at the chip level, as illustrated in the process flow chart presented in Figure 1b. For $E_2$ and $E_3$, a 1 nm thick Al seeding layer was deposited by electron-beam evaporation onto the graphene surface at the deposition rate of 1 Å $s^{-1}$ to promote nucleation of the subsequent dielectric layer. The deposited Al was further oxidized in a load lock chamber for 5 min in a 50 Torr $O_2$ environment to facilitate controlled conversion into $AlO_x$. Subsequently, a 30 nm thick $Al_2O_3$ encapsulation layer was deposited by ALD at 200 °C for all encapsulation schemes ($E_1$–$E_3$). For $E_3$, an additional 2 h anneal at 200 °C was performed under vacuum in the ALD reactor immediately before encapsulation to evaluate the effect of annealing on dielectric quality and electrical performance.

**(a)**

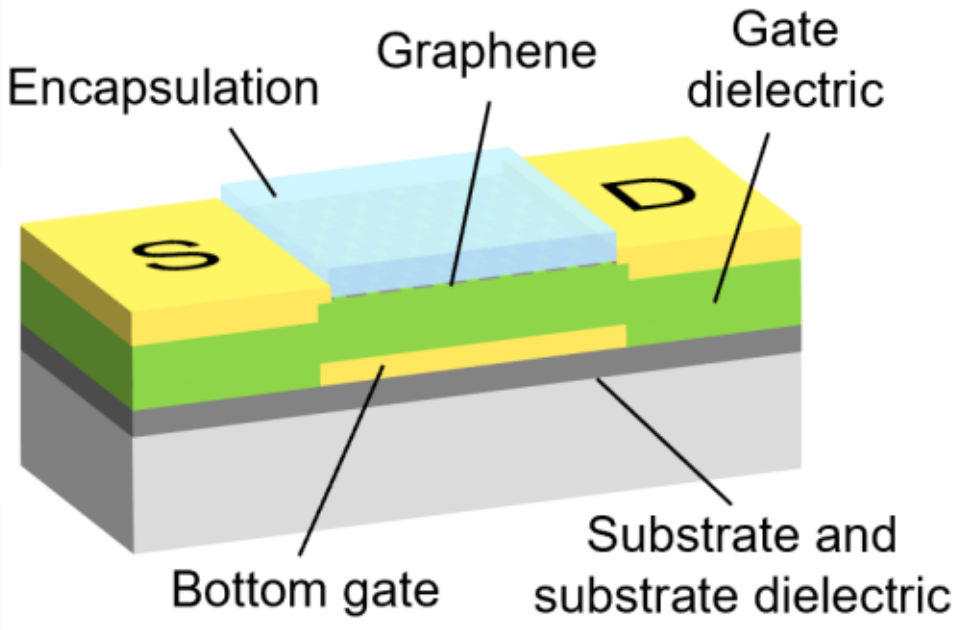

**(b)**

| | | $E_1$ | $E_2$ | $E_3$ |
| --- | --- | --- | --- | --- |
| Encapsulation | Deposition | ALD 30 nm $Al_2O_3$ (200 °C) | | |
| | Annealing | - | | 2 h (200 °C) |
| | Seeding layer | - | Al 1 nm + Oxidation | |
| | Graphene | | | |
| | Gate dielectric | ALD 7 nm $Al_2O_3$ + 3 nm $HfO_2$ | | |
| | Gate & contacts | 3 nm Ti + 30 nm Au | | |

Figure 1. a) Schematic of the back-gated GFET structure and b) process flows for the encapsulation schemes $E_1$–$E_3$.

The transfer characteristics of the GFETs were measured at a constant drain-source bias of 100 mV by recording the drain current $I_d$ as a function of gate-source voltage $V_{GS}$ for a set of channel widths ($W$ = 10–50 μm) and lengths ($L$ = 5–45 μm). The measured current values were converted to channel resistance ($R_{channel}$) and normalised to sheet resistance ($R_{sh} = R_{channel}\ W/L$). The measured normalized transfer characteristics are shown in Figure 2. The as-fabricated channel dimensions were corrected based on scanning electron microscopy (SEM) measurements, with offsets of -0.2 μm and -1.4 μm applied for the channel widths and lengths, respectively. Hysteresis was characterized by sweeping the gate voltage in both forward and backward directions for the same set of GFETs. The hysteresis ($\Delta V_{Dirac}$) was defined as $V_{Dirac,backward} - V_{Dirac,forward}$. Finally, acceptance criteria for the measured devices were defined as on/off ratio greater than 4, sheet resistance ($R_{sh} = R_{channel}\ W/L$) at $V_{Dirac}$ below 10 kΩ, and a gate leakage current below 100 nA.

Capacitance-voltage (CV) characteristics of metal-insulator-graphene capacitors were measured using an AC signal amplitude of 0.1 V at a frequency of 10 kHz. The measurements were performed on capacitors with dimensions of $W = 400$ μm and $L = 250$ μm. The resulting voltage-dependent capacitance values were converted to capacitance per unit area and subsequently used for more accurate carrier concentration and mobility extraction.

The gated transfer length method (TLM) was applied to transfer characteristics normalized to the Dirac voltage ($V_{\text{Dirac}}$) and expressed as a function of gate voltage overdrive ($V_{\text{GSO}} = V_{\text{GS}} – V_{\text{Dirac}}$). The total device resistance ($R_{\text{total}}$) includes contributions from carrier transport through the channel ($R_{\text{channel}}$) and the graphene/metal contacts ($R_{\text{c}}$). The channel sheet resistance ($R_{\text{sh}}$) and $R_{\text{c}}$ were extracted by fitting the total device resistance at each $V_{\text{GSO}}$ according to Eq. (1):

$$R_{\text{total}} = 2R_{\text{c}} + R_{\text{channel}} = 2R_{\text{c}} + \frac{R_{\text{sh}}}{W} L, \tag{1}$$

where $W$ and $L$ are the channel width and length. From the linear fit of $R_{\text{total}}$ as a function of the channel length, $R_{\text{sh}}$ and $R_{\text{c}}$ were obtained from the slope and intercept, respectively.

The gate-induced charge carrier concentration $n(V_{\text{GSO}})$ was determined from the CV measurements as follows:

$$n(V_{\text{GSO}}) = \frac{1}{\text{e}} \int_0^{V_{\text{GSO}}} C_{\text{g}}(V) \, dV, \tag{2}$$

where e is the elementary charge $1.6 \times 10^{-19}$ C and $C_{\text{g}}(V)$ is the measured gate capacitance per unit area. Based on the Drude transport model[26], the gated-TLM mobility was then calculated from the extracted sheet resistance and carrier concentration according to

$$\mu^{\text{TLM}} = \frac{1}{R_{\text{sh}}} \frac{1}{n(V_{\text{GSO}})}. \tag{3}$$

The applicability of the Drude model decreases as the carrier concentration approaches the charge neutrality point (small $V_{\text{GSO}}$).[26] Consequently, the reported carrier mobilities were determined at carrier concentrations of $-1 \times 10^{12}$ $cm^{-2}$ for the hole branch and $1 \times 10^{12}$ $cm^{-2}$ for the electron branch.

# 3. Results and discussion

The measured transfer characteristics with dimension-normalized sheet resistance ($R_{\text{sh}}$) values and the statistical distribution of the Dirac voltages ($V_{\text{Dirac}}$) are presented in Figure 2. The dataset comprises 135 measured devices for each encapsulation condition ($E_1$–$E_3$) and 60 devices for the unencapsulated sample at a gate voltage range of -2 to 5 V, with only devices satisfying the predefined acceptance criteria included in the statistical analysis.

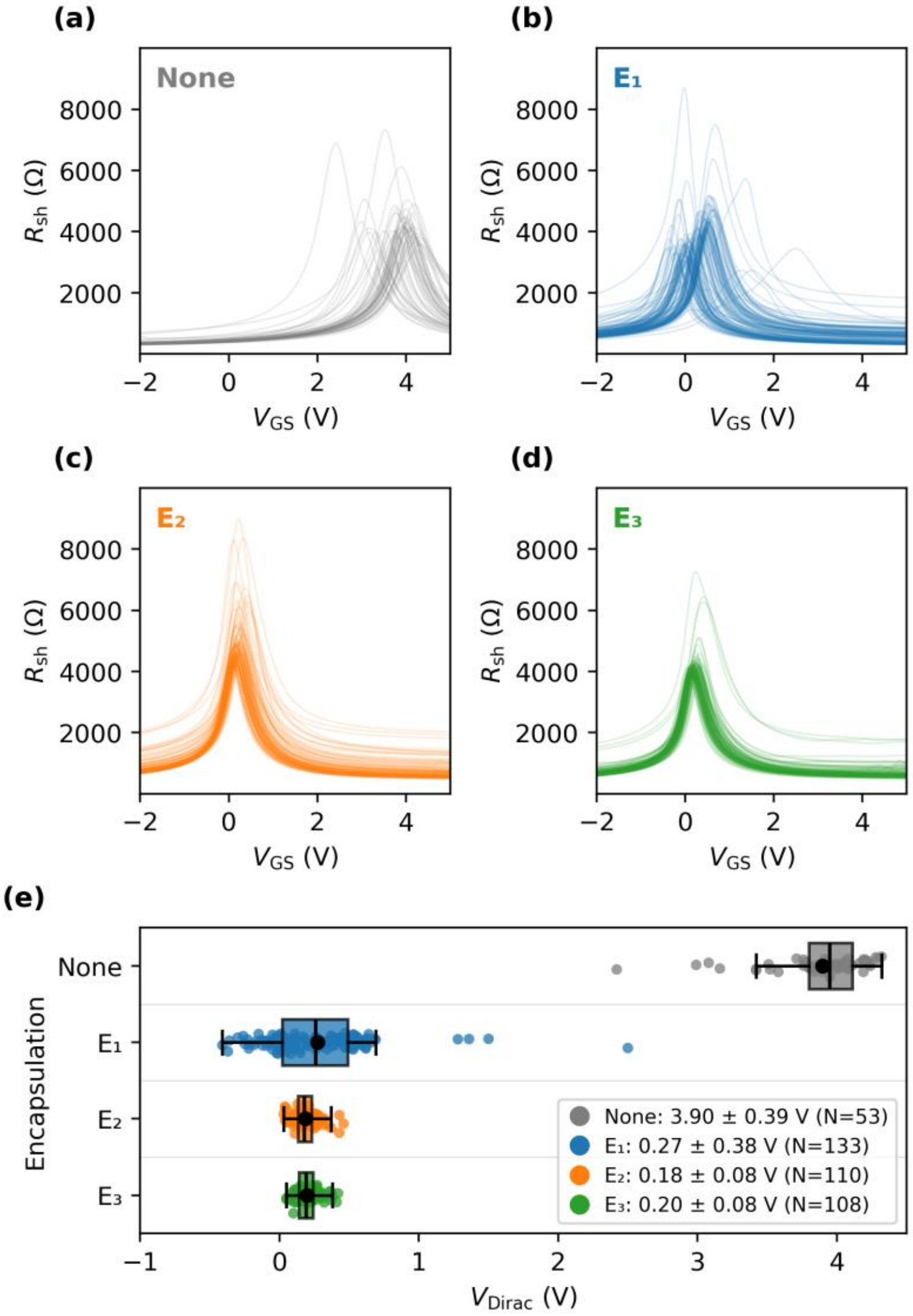

Figure 2. Sheet resistance normalized transfer characteristics of GFETs for a) unencapsulated devices (None), b) sample $E_1$, c) sample $E_2$, d) sample $E_3$. e) Extracted Dirac voltages ($V_{Dirac}$) grouped by encapsulation condition, presented as boxplots with overlaid individual device values. The legend reports the mean $V_{Dirac}$ ± standard deviation (SD) and device counts (N) for each group.

Across all encapsulated device sets in Figure 2, the charge neutrality point is observed to move towards $V_{GS} = 0$ when compared to the unencapsulated sample. Some of the devices with smaller channel dimensions show higher sheet resistance, likely due to the increased influence of local defects within the reduced channel area. The unencapsulated devices exhibit Dirac point voltages at large positive gate voltages of 3.90 (SD = 0.39) V, indicating stronger extrinsic p-type doping, while all the encapsulated devices ($E_1$–$E_3$) show systematically shifted maxima toward lower gate voltages. The effects of encapsulation are further quantified in Figure 2e, where the extracted $V_{Dirac}$ distributions illustrate both a reduction in the average Dirac voltage and a suppression of device-to-device variability. In particular, the metal-seeded encapsulation yields Dirac voltages centered close to zero, with $V_{Dirac}$ of 0.18 (SD = 0.08) V for $E_2$ and 0.20 (SD = 0.08) V for $E_3$. By comparison, the directly encapsulated sample exhibits a higher variability, with $V_{Dirac}$ of 0.27 (SD = 0.38) V, a trend consistent with the improved uniformity of the graphene-dielectric interface enabled by metal-seeded nucleation[21,23].

In addition to the observed stabilization and shift of the Dirac voltages, the impact of the encapsulation strategy on electrostatic behavior is further reflected in the hysteresis characteristics of $E_1$–$E_3$, presented in Figure 3.

Representative transfer curves for $E_1$–$E_3$ in Figure 3a) show relatively minimal hysteresis, with a reduced separation between the sweeps in $E_2$ and $E_3$ when compared to $E_1$. This trend is quantified in Figure 3b, where the extracted hysteresis $\Delta V_{\text{Dirac}}$, defined as the difference between the forward and backward Dirac voltages, is summarized for all encapsulated device sets. While $E_1$ exhibits higher average hysteresis of 0.44 (SD = 0.23) V, $E_2$ and $E_3$ show significantly reduced values and narrower distributions of 0.17 (SD = 0.03) V and 0.20 (SD = 0.09) V, respectively. Although $E_3$ exhibits a slightly broader distribution than $E_2$, the difference is modest compared with the reduction achieved relative to $E_1$, indicating that both metal-seeded approaches effectively suppress hysteresis.

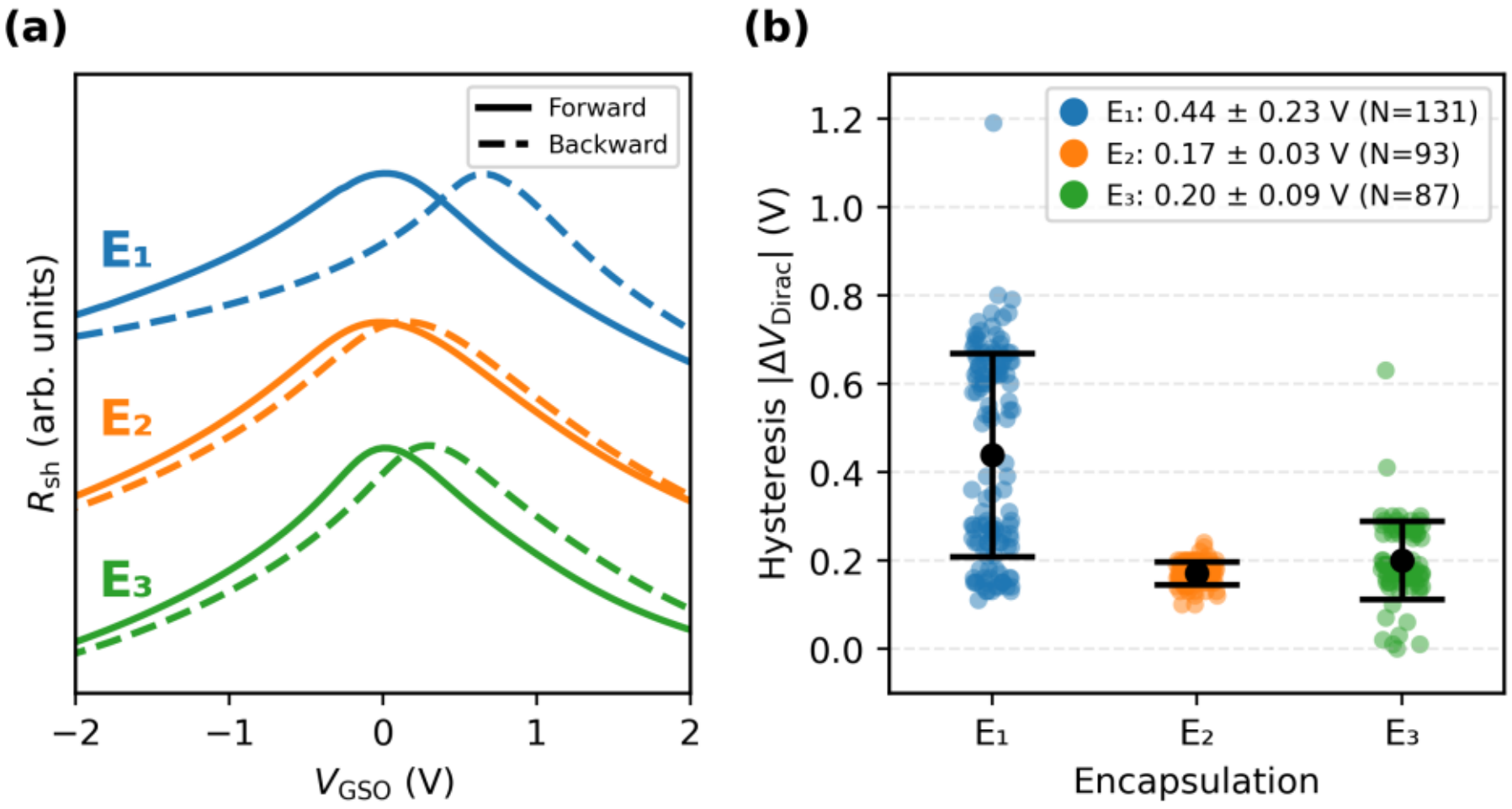

Figure 3. a) Representative forward (solid) and backward (dashed) transfer characteristics presented as geometry-normalized sheet resistance ($R_{\text{sh}}$, arbitrary units), shown for $V_{\text{GSO}}$ values between -2 and +2 V. b) Statistical distributions of the extracted hysteresis ($\Delta V_{\text{Dirac}}$) for $E_1$–$E_3$, with mean values and standard deviations indicated.

To assess the uniformity of the channel resistance across device dimensions and enable carrier mobility extraction, gated TLM analysis was conducted on the GFET channels. Figure 4 shows representative $V_{\text{Dirac}}$-normalized transfer characteristics for a set of devices with a fixed channel width and varying channel lengths. The systematic increase in $R_{\text{total}}$ with channel length observed across most devices is consistent with the expected channel-length dependence of channel resistance, providing a basis for the subsequent carrier mobility extraction.

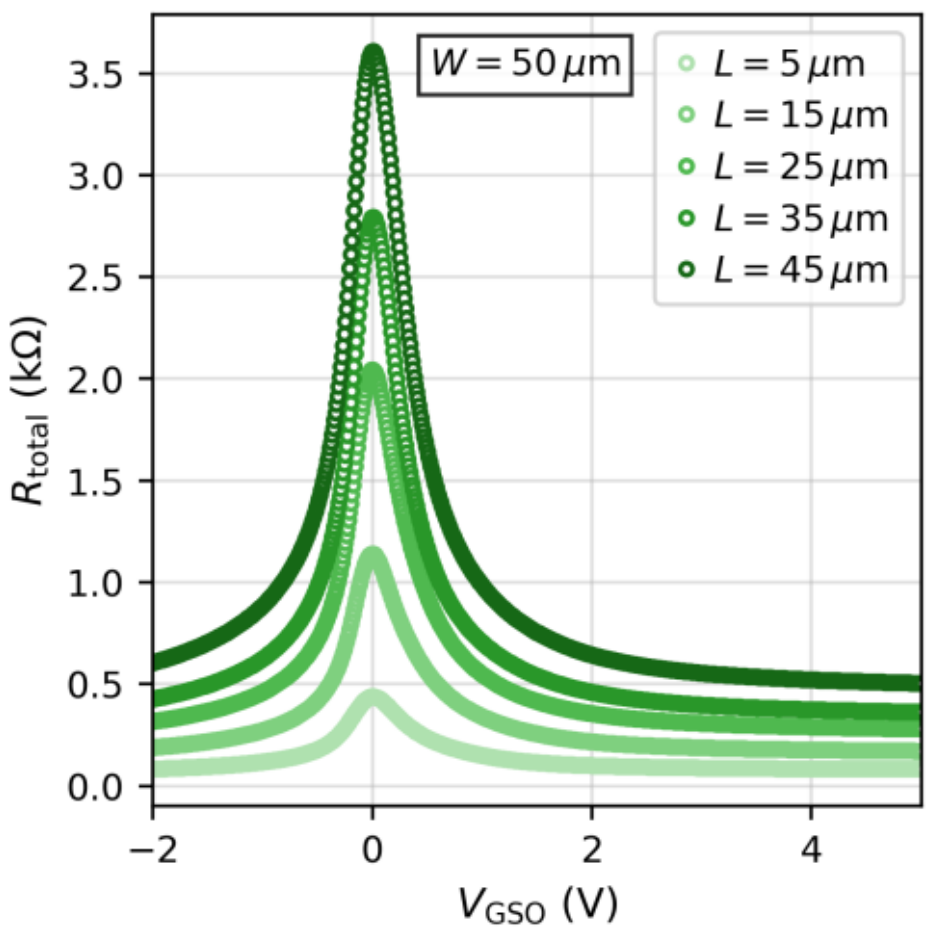

Figure 4. Representative Dirac-normalized gated TLM transfer curves for $E_3$ devices with a fixed channel width of W = 50 μm and lengths ranging from L = 5 to 45 μm.

The impact of the encapsulation strategy on carrier transport is summarized in Figure 5, where the carrier mobility is extracted according to Eq. (3) using capacitance data obtained from the corresponding CV measurements for each strategy $E_1$–$E_3$. A systematic dependence on encapsulation approach is observed for both electron and hole mobility distributions, with both carrier types displaying a similar trend. For hole mobility, $E_3$ exhibits the highest mean value of 2713 (SD = 245) $cm^2$ $V^{-1}$ $s^{-1}$, followed by $E_1$ with 2679 (SD = 353) $cm^2$ $V^{-1}$ $s^{-1}$, while $E_2$ shows the lowest value of 2213 (SD = 102) $cm^2$ $V^{-1}$ $s^{-1}$. The metal-seeded approaches, particularly $E_2$, show narrower distributions in both doping and mobility. However, these improvements are accompanied by a reduction in carrier mobility. Notably, the inclusion of a pre-deposition annealing step in $E_3$ partially recovers the carrier mobility relative to $E_2$ while maintaining the narrow Dirac voltage distributions observed for metal-seeded encapsulation. This behavior suggests that the mobility degradation associated with metal-assisted dielectric nucleation may originate from disorder at the graphene-dielectric interface, potentially increasing carrier scattering and thereby reducing mobility.[21] Importantly, mobilities exceeding 2000 $cm^2$ $V^{-1}$ $s^{-1}$ are maintained across all encapsulation strategies, demonstrating the preservation of high-quality transport within the encapsulated GFET architecture.

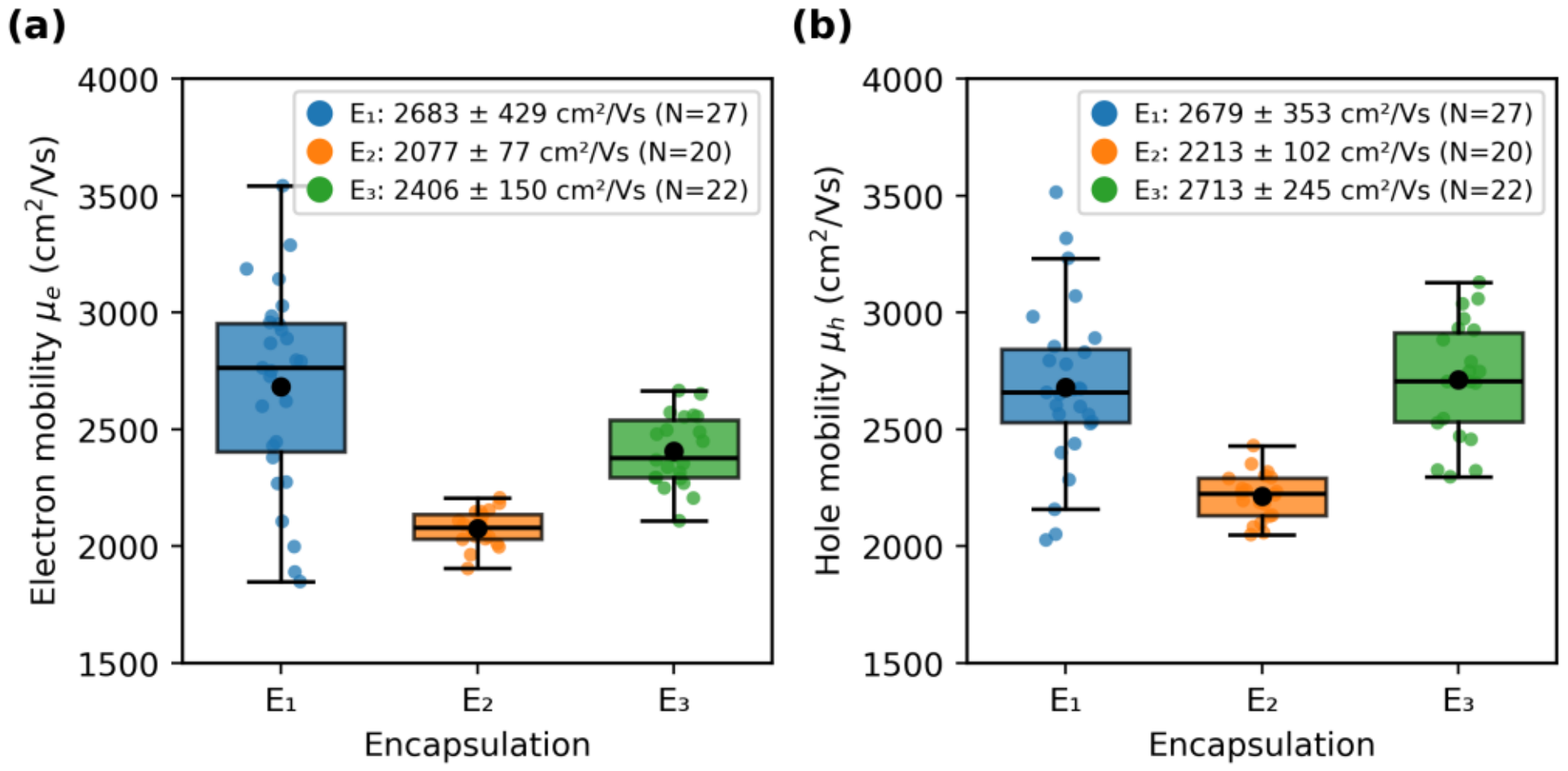

Figure 5. Statistical distributions of a) electron ($\mu_e$) and b) hole mobilities ($\mu_h$) for GFETs with encapsulation strategies $E_1$–$E_3$.

# 4. Conclusions

We have systematically evaluated $Al_2O_3$-based encapsulation strategies for GFETs, with an emphasis on the roles of metal-seeding and pre-deposition annealing. Using a statistically significant device population fabricated on an identical device platform, we quantified the influence of encapsulation conditions on GFET electrical performance. Metal-seeded encapsulation resulted in near-zero Dirac voltages, reduced hysteresis, and improved device-to-device uniformity when compared to direct ALD encapsulation, indicating improved control of the graphene-dielectric interface. While the introduction of a seeding layer was associated with a reduction in carrier mobility, the inclusion of a subsequent pre-deposition annealing step facilitated mobility recovery while preserving the improved electrical characteristics achieved through metal-assisted dielectric nucleation. The combination of metal seeding and annealing yielded low Dirac voltages, reduced hysteresis, and hole mobilities exceeding 2700 $cm^2\ V^{-1}\ s^{-1}$.

The results highlight the importance of graphene-dielectric interface engineering in determining GFET performance and provide a quantitative framework for comparing dielectric encapsulation schemes. Importantly, all investigated methods rely on fabrication processes compatible with large-scale manufacturing, making the findings relevant to the development of wafer-scale graphene technologies. The demonstrated encapsulation strategy provides a practical route toward GFET applications requiring excellent electrical performance with improved device stability and reproducibility. Future work could explore alternative seeding materials, such as $SiO_2$, and longer ALD precursor pulses during the initial deposition cycles to further enhance dielectric nucleation and interface quality. Overall, this study supports the continued development of high-performance graphene-based electronic platforms and contributes to the broader understanding of dielectric integration and interface engineering in two-dimensional material systems.

# ASSOCIATED CONTENT

## AUTHOR INFORMATION

### Corresponding Author

* E-mail: anni.virta@vtt.fi

### Author Contributions

The manuscript was written through contributions of all authors.

# ACKNOWLEDGMENT

The authors acknowledge the support by the European Union's Horizon 2020 research and innovation program under the grant agreement 2D-EPL (952792) and by the European Union’s Horizon Europe research and innovation program under the grant agreements 2D-PL (101189797) and MUNASET (101119473).